%% file: main.tex
\documentclass[11pt]{article}

\usepackage[margin=1in]{geometry}
\usepackage[T1]{fontenc}
\usepackage{lmodern}
\usepackage{microtype}
\usepackage{amsmath,amssymb}
\usepackage{booktabs}
\usepackage{tabularx}
\usepackage{enumitem}
\usepackage{xcolor}
\usepackage[hidelinks]{hyperref}
\usepackage{url}

\newcommand{\repo}{\url{https://github.com/henryzhangpku/autonomous-quant-researcher}}
\newcommand{\bps}{\,bps}

\input{author-note}

\title{Testing the Premises Behind Popular Technical-Analysis Scripts\\
under Pre-Registration}
\author{\paperauthor}
\date{November 2026}

\begin{document}
\maketitle

\begin{abstract}
The most popular technical-analysis scripts on retail charting platforms are
not textbook indicators but drawn constructs: Fibonacci retracements,
regression channels, moving-average ribbons, recency-weighted support levels
and pivot-anchored channels. Testing each script would test its author. We
instead extract the small number of falsifiable premises the scripts share
and test each one, at its conventional parameters, with one frozen rule and no
parameter search. We add eight textbook oscillator claims, the
volatility-squeeze premise, five pivot-anchored channel claims at a published
script's defaults, a 232-cell grid of single-condition daily rules, and a
hidden-Markov-model (HMM) regime trading system. Every test was
pre-registered, run through one open-source engine with a fixed battery of nine
gates, judged on a session-weighted portfolio mean, and compared with simply
being long. Nothing is supported. One premise, a rising regression
channel bought at its lower band, passed all nine discovery gates and then lost
22\bps\ per session in validation. In validation every drawn-construct premise
did worse than being long, the 0.618 Fibonacci decile was beaten by both of its
neighbours in both windows, the squeeze preceded moves half the size of an
ordinary session, and channel breakouts reverted on both sides at once. All
four discovery passers in the rule grid were one feature in both directions,
an artifact of a window in which being invested paid. We report every rule,
and we explain why several holdouts were deliberately left unread.
\end{abstract}

\section{Introduction}

Technical analysis has a long academic record and an even longer retail one.
Brock, Lakonishok and LeBaron~\cite{brock1992simple} found that simple
moving-average and trading-range-break rules appeared to carry information on
a century of Dow Jones data. Sullivan, Timmermann and
White~\cite{sullivan1999data} revisited those rules with the Reality
Check~\cite{white2000reality}, which corrects for the full universe of rules
searched, and showed how much of the apparent evidence the search itself can
produce. Lo, Mamaysky and Wang~\cite{lo2000foundations} made chart patterns
testable by detecting them with nonparametric kernel regression, and Park and
Irwin~\cite{park2007what} surveyed the profitability literature and found that
many positive results are weakened by data snooping, ex-post rule selection
and the treatment of costs. Trend-following itself is not in question:
time-series momentum is documented across asset classes over long
samples~\cite{moskowitz2012time}, and Valeyre~\cite{valeyre2025breaking} finds that
the average CTA's returns fit the analytical Sharpe ratio of a single
exponential-moving-average trend rule~\cite{grebenkov2014following}, so a basket
of more elaborate indicators adds little beyond the risk of cherry-picking.
The question here is narrower. More recently, Deep et
al.~\cite{deep2025walkforward} test interpretable, hypothesis-driven trading
rules walk-forward across many out-of-sample periods with costs, the same
discipline applied here to retail premises.

The rules retail traders actually load onto their charts are different. Of the eleven
scripts listed in one popular charting platform's trend-analysis category on
23 August 2026, three were Fibonacci tools (two of them in the top three by
likes), two were drawn zones (order blocks and support/resistance), two were
regression channels or moving-average ribbons, one was chart-pattern
detection, one was order flow and one was an RSI scalper. None was a MACD or an
ADX. The scripts are many and the premises they rest on are few: a level
derived from the recent range is special; a well-fitted channel predicts where
price returns; a stacked ribbon beats a single average; a recent low is
support; an oversold oscillator reverts.

This paper tests the premises rather than the scripts. Each premise gets one
rule at conventional parameters, written down before any data for the test was
staged, with no grid and no alternatives: searching parameterisations is what
produced the findings that died in earlier campaigns of the same
engine~\cite{zhang2026engine}, and what the Reality Check penalises after the
fact. Three design choices drive most of the results:

\begin{enumerate}[leftmargin=*,itemsep=2pt]
\item \textbf{The baseline is being long.} An indicator that is profitable but
no better than always holding the same names has demonstrated nothing.
\item \textbf{The session, not the trade, is the unit.} Ten names going
oversold on the same morning are one bet on one market. Trade-weighted means
count it ten times; we gate on the session-weighted portfolio mean.
\item \textbf{A threshold must be special to count.} Where a premise names a
level (0.618, an RSI of 10 or 30, a 1.96 band), we also report the payoff by
decile of the underlying quantity; if the profile is a smooth gradient, the
level is a point on a slope and is not supported, even where the rule pays.
\end{enumerate}

\section{The premises tested}\label{sec:premises}

All rules decide once per session at the close and are paid on the next
session's open-to-close return unless stated otherwise. Feature names below are
those of the engine's daily-bars family; each is computed causally from bars
up to and including the decision session.

\subsection{Drawn constructs}

\paragraph{P1: Fibonacci retracement.} In an uptrend, a pullback to the 0.618
retracement of the recent range predicts a higher next session. Rule:
$\textit{trend\_slope}_{20}>0$ and $0.33\le\textit{rsv}_{20}\le0.45$, where
$\textit{rsv}_{20}$ is position in the 20-day range (a retracement $R$ from the
high sits at $\textit{rsv}=1-R$). P1 supports Fibonacci only if the
$\textit{rsv}_{20}$ decile containing the 0.618 retracement beats both
neighbours.

\paragraph{P2: Regression channel.} A rising, well-fitted channel predicts a
higher next session when price sits at its lower band. Rule:
$\textit{trend\_slope}_{20}>0$, $\textit{trend\_r2}_{20}>0.5$ and range
position below 0.33.

\paragraph{P3: Moving-average ribbon.} A bullishly stacked ribbon beats a
single moving average. Rule: price above its 5-day average, the 5-day average
above the 20-day, and price above its 60-day average. Control, evaluated
identically: price above its 20-day average. P3 is supported only if the ribbon
also beats the control in every split.

\paragraph{P4: Support weighted by recency.} Price within 2\% of a recently set
20-day low predicts a higher next session.

\subsection{The eight indicator claims}

One rule per claim at its conventional setting, each stated in the direction
its own literature states it:
I1 RSI-2 oversold ($\textit{rsi}_2<10$, long);
I2 RSI-2 overbought ($\textit{rsi}_2>90$, short);
I3 RSI-14 oversold ($\textit{rsi}_{14}<30$, long);
I4 RSI-14 overbought ($\textit{rsi}_{14}>70$, short);
I5 MACD histogram positive (long);
I6 Bollinger \%B below the lower band ($\%B<0$, long);
I7 streak reversal (three or more consecutive down closes, long);
I8 streak continuation (three or more consecutive up closes, long).
I1/I2 and I3/I4 are one indicator at both ends and I7/I8 are mirror claims;
genuine support looks like one side working and its mirror failing, while both
sides ``working'' points at the instrument's drift. For I1--I6 the
discriminating test asks whether the decile containing the threshold beats its
interior neighbour.

The Bollinger squeeze premise, that low bandwidth precedes expansion, makes no
claim about direction. It was therefore tested as a magnitude claim only: mean
absolute next-session move in the lowest bandwidth decile against all other
sessions, explicitly not as a trading rule.

\subsection{Pivot-anchored channel breakouts}

A published channel script re-anchors a regression channel at confirmed swing
pivots, so its length is a property of the tape rather than a parameter, and
signals a breakout when a confirmed close leaves a band of a channel that
passes its own fit test. Only its premise and numeric defaults were ported,
read from its published source rather than its description page: a pivot
lookback of 10 on a daily chart, minimum fit quality $|r|\ge0.50$, at least 5
fitted bars, a band half-width of 1.96 residual standard deviations, and an
optional ADX(14) filter at 20. Two deviations were recorded in advance: the
decision uses the confirmed bar $t$ at its close (the script's lagged bar is
the live-chart equivalent), and the anchor is capped at 250 sessions so that a
frozen snapshot assigns the same value to a session regardless of how much
history was staged. The claims are S1 upside breakout, long; S2 downside
breakout, short; S3 and S4, the same with ADX~$\ge20$; and S5, a control that
re-expresses P2's band-reversion premise on the anchored channel (fit
$r\ge0.5$ and band position below $-1.96$, long).

\subsection{The 232-cell single-rule grid}

The grid crosses single conditions on daily features (one-, five- and 20-day
returns, gaps, close position in the day's range, volume ratios, realised
volatility and distance from 20-day extremes) with fixed thresholds,
both comparison directions, long and short sides, and two payoff modes
(close-to-close and open-to-close), for 232 cells on SPY, QQQ, IWM, DIA, XLF,
XLE, XLK and SMH. There is no language-model proposer: the grid is the
pre-registration. Two follow-up campaigns, each a new frozen contract, changed
exactly one thing: the payoff became benchmark-relative (each symbol's forward
return minus SPY's over the same interval), and then the universe was widened
to 30 sector, index and thematic funds.

\subsection{An HMM regime trading system}

The last test takes a complete, widely shared recipe rather than a single
premise: a Gaussian hidden Markov model~\cite{hamilton1989new} labels each bar
with a market regime (named states such as CALM\_UP, CHOP, STRESS and CRASH),
a base trend rule trades within favourable regimes, positions are sized by a
Kelly fraction measured on the fit window and capped by regime, and an
auxiliary setup classifier can scale or veto entries, optionally abstaining
when its confidence is low. Sizing leaves a floor only once the model's
probability of the active state is calibrated against its persistence (expected
calibration error below 0.05). The recipe's own acceptance gates were written
before any data was staged (Table~\ref{tab:hmm}); seven arms that isolate
each layer share identical data, costs and limits.

\section{Pre-registered design}\label{sec:design}

\subsection{Universe, data and splits}

The three technical-analysis campaigns share one universe and one calendar:
SPY, QQQ, IWM, NVDA, AAPL, MSFT, AMZN, GOOGL, META, TSLA, AVGO and IBIT on
daily bars from 1 April 2019 to 19 August 2026, split by the staging manifest
as produced into discovery (2019-04-01 to 2023-08-31), validation (2023-09-01
to 2025-02-25) and holdout (2025-02-26 to 2026-08-19). The channel snapshot
ends one session earlier and its discovery split ends on 2023-08-30. IBIT has
no data before 2024, so discovery effectively holds eleven names; the
indicator campaign's discovery split has 12{,}254 symbol-sessions and the
channel campaign's 12{,}243.

The rule grid uses 1{,}240 sessions on eight ETFs (9{,}920 causal rows), with
discovery 2021-08-31 to 2024-08-15, validation 2024-08-16 to 2025-08-13 and
holdout 2025-08-14 to 2026-08-10, frozen at preparation time. The HMM system
is evaluated walk-forward. On SPY daily the model is fitted on data to
1~January 2022, validated to 1~January 2023 and traded out of sample from
3~January 2023 to 1~October 2026 (940 sessions), with 31 refits on an
expanding window. On BTC/USD hourly it is fitted to 1~January 2024, validated
to 1~July 2024 and traded out of sample from 1~July 2024 to 3~October 2026
(19{,}729 candles), with 27 refits.

\subsection{Costs}

Daily-bar rules pay 5\bps\ per trade, the family default, and every rule must
also survive a doubled cost. These costs are assumptions, not measured fills.
The HMM system pays 3\bps\ per side on SPY and 15\bps\ per side on bitcoin.

\subsection{The gate battery}

Every daily-bar candidate is scored on each split by the same unmodified
evaluator, one subprocess per claim, against nine gates: (1) a minimum number
of trades; (2) a minimum number of sessions; (3) symbol breadth, a minimum
number of names with at least five trades; (4) a maximum single-symbol
concentration; (5) a positive session-weighted mean net P\&L; (6) a positive
mean in both halves of the split; (7) a positive mean after removing the best
session; (8) a positive mean at doubled cost; and (9) at least 40\% of symbols
individually profitable. For the twelve-name universe the floors are 80, 35
and 35 trades in discovery, validation and holdout, at least six active
symbols and at most 0.35 concentration. The pre-registrations of the premise
and channel campaigns quoted the family's looser single-name floor of 40/15/15
qualifying days; the family contract applied instead, so the bar was raised,
never lowered, and no verdict turns on it.

Gates 5--8 are computed on the session series: the evaluator averages net
P\&L across a session's trades and then across sessions, so a market-wide
condition that fires on every name at once counts once. Throughout, ``per-trade'' denotes the trade-weighted mean and ``portfolio''
the session-weighted mean that the gates use.

\subsection{Decision rules}

For the premise, indicator and channel campaigns, a claim is \textsc{supported}
only if its net expectancy is positive in discovery, validation \emph{and}
holdout, beats the always-long baseline in all three, meets the sample floor
in all three, and (where a level is named) passes its discriminating test.
Anything else is \textsc{not supported}; a negative median across splits is
\textsc{refuted}; a rule that fires too rarely is \textsc{untestable},
explicitly not refuted. For the grid, at most three discovery passers form a
shortlist that alone goes to validation.

\paragraph{A baseline defect, found on execution.} The first two
pre-registrations defined the baseline as being long ``the same instrument on
the same sessions''. For a long-only rule that is the rule itself, and the
comparison printed back exactly equal for six of eight indicator claims. We
report the substantive comparison, long every name on every session of the
split, computed alongside; the channel pre-registration corrected the wording,
and no premise verdict turns on it.

\subsection{Multiple comparisons}

Under independence at a conventional threshold, roughly 0.4 of the eight
indicator claims and 0.25 of the five channel claims would clear by chance.
More importantly, the three campaigns read the same discovery window: four premises plus a control,
eight indicator claims and five channel claims, for 18 pre-registered claims
in all. That burden accumulates even though each campaign was registered
separately, and a survivor would have been read against 18, not against its
own campaign's count~\cite{white2000reality,sullivan1999data}. No survivor
emerged, so no correction was needed.

\subsection{Holdout policy, and why some holdouts were left unread}

Every pre-registration states that the holdout is not read until discovery and
validation are complete and the pre-registration has been compared against the
result. The decision rules above make a stronger policy possible: because
\textsc{supported} requires a positive result in every split, a claim that is
already negative in an earlier split cannot be rescued by a later one. Reading
a sealed window that cannot alter any verdict spends evidence for nothing.

Accordingly, the premise campaign found all four premises negative in
validation and left its holdout unread; the indicator and channel campaigns
found nothing that cleared discovery and left validation and holdout unread;
and no grid campaign opened its holdout. The premise holdout and the indicator
and channel validation and holdout windows are the same calendar windows on
the same universe, so opening any of them for one campaign would spend it for
every later one. All of them remain sealed and available for a future pre-registered test.

\section{Results}\label{sec:results}

\subsection{Drawn constructs}

The premise campaign was first run on bars that were not split-adjusted, so
each of the eight stock splits in the universe rendered as a one-day crash
(GOOGL's 20:1 split as $-95.1\%$, NVDA's 10:1 as $-89.9\%$) and corrupted
features for weeks afterwards. It was re-run on split-adjusted bars with the
same frozen rules and splits; Table~\ref{tab:premises} reports both runs, and
every verdict is unchanged.

\begin{table}[t]
\centering
\small
\begin{tabular}{@{}lrrrrl@{}}
\toprule
 & \multicolumn{2}{c}{Split-adjusted} & \multicolumn{2}{c}{Unadjusted (original)} & \\
\cmidrule(lr){2-3}\cmidrule(lr){4-5}
Premise & Discovery & Validation & Discovery & Validation & Verdict \\
\midrule
P1 Fibonacci retracement & $+4.06$ & $-36.24$ & $+3.06$ & $-30.10$ & not supported \\
P2 Regression channel & $+14.72^{\ast}$ & $-22.64$ & $+16.26^{\ast}$ & $-22.32$ & not supported \\
P3 Moving-average ribbon & $-7.67$ & $-7.18$ & $-7.48$ & $-7.14$ & refuted \\
\quad control: single MA & $-0.06$ & $-4.61$ & $+0.03$ & $-4.19$ & --- \\
P4 Support, recency (intended) & $-10.00$ & $-9.82$ & $-12.96$ & $-11.08$ & refuted \\
P4 Support (as literally frozen) & $-4.50$ & $-6.99$ & $-6.21$ & $-6.67$ & refuted \\
Baseline: always long & $+0.69$ & $-3.11$ & $+0.70$ & $-3.11$ & --- \\
\bottomrule
\end{tabular}
\caption{Drawn-construct premises. Net session-weighted portfolio mean, bps
per session, after 5\bps\ per trade. $^{\ast}$Passed all nine discovery gates.
The holdout was not read.}
\label{tab:premises}
\end{table}

All four premises fail at validation, and in validation every one of them is
worse than simply being long: $-36.24$, $-22.64$, $-7.18$ and $-9.82$\bps\
against the baseline's $-3.11$ on adjusted bars. The ribbon loses to its own single-moving-average control
in both splits, so even its relative claim fails.

\paragraph{A units error in the pre-registration.} P4 was frozen with a
recency condition written as if the feature were a day count ($\le3$). The
feature is normalised to $[0,1]$, with 1.0 meaning the low was set in the
decision session, so the literal condition matched every row, and a $\le$
threshold selects stale lows, the opposite of the premise. Both readings were
run and reported, and both are refuted.

\paragraph{The Fibonacci level is not special.} Table~\ref{tab:fib} gives the
discriminating test on adjusted bars. The pre-registration required the decile
containing the 0.618 retracement ($\textit{rsv}$ 0.3--0.4) to beat both
neighbours. It loses to both, in both splits, and it is the worst decile in
discovery. (A first draft placed 0.618 at $\textit{rsv}$ 0.6--0.7; the
mapping was corrected before publication.) Beyond the level, the profile itself barely persists:
the correlation between the discovery and validation decile shapes is
$r=+0.179$ on adjusted bars, with 6 of 10 deciles keeping their sign (the
unadjusted run gave $r=-0.055$ and 5 of 10).

\begin{table}[t]
\centering
\small
\begin{tabular}{@{}lrrl@{}}
\toprule
$\textit{rsv}_{20}$ decile & Discovery & Validation & Fibonacci level \\
\midrule
0.0--0.1 & $+15.94$ & $-1.51$ & \\
0.1--0.2 & $+1.48$ & $+14.23$ & \\
0.2--0.3 & $+1.04$ & $+5.87$ & 0.786 retracement \\
\textbf{0.3--0.4} & $\mathbf{-8.52}$ & $\mathbf{-9.91}$ & \textbf{0.618 retracement} \\
0.4--0.5 & $-8.46$ & $+0.55$ & \\
0.5--0.6 & $-2.90$ & $-13.03$ & 0.500 retracement \\
0.6--0.7 & $+5.26$ & $+4.09$ & 0.382 retracement \\
0.7--0.8 & $+3.02$ & $-11.07$ & 0.236 retracement \\
0.8--0.9 & $+3.71$ & $-9.69$ & \\
0.9--1.0 & $-3.23$ & $-3.63$ & \\
\bottomrule
\end{tabular}
\caption{Next-session net return (bps) by decile of position in the 20-day
range, split-adjusted bars. A retracement $R$ from the high sits at
$\textit{rsv}=1-R$.}
\label{tab:fib}
\end{table}

\subsection{The eight indicator claims}

Nothing cleared discovery (Table~\ref{tab:indicators}). All eight claims fail
the both-halves gate: each has a negative half inside discovery, so whatever
the indicators measure is episodic rather than a standing property of the
tape. Validation and holdout were never read.

\begin{table}[t]
\centering
\small
\begin{tabular}{@{}llrrrr@{}}
\toprule
Claim & Rule & $n$ & Per-trade & Portfolio & Gap \\
\midrule
I1 RSI-2 oversold & $\textit{rsi}_2<10$ & 1178 & $+29.48$ & $+14.34$ & 15.14 \\
I2 RSI-2 overbought & $\textit{rsi}_2>90$, short & 2018 & $-2.85$ & $-7.67$ & 4.82 \\
I3 RSI-14 oversold & $\textit{rsi}_{14}<30$ & 258 & $+37.77$ & $-6.91$ & 44.68 \\
I4 RSI-14 overbought & $\textit{rsi}_{14}>70$, short & 1158 & $-8.41$ & $-16.41$ & 7.99 \\
I5 MACD histogram & histogram $>0$ & 6368 & $+1.25$ & $+0.30$ & 0.95 \\
I6 Bollinger lower & $\%B<0$ & 573 & $+20.19$ & $+4.07$ & 16.12 \\
I7 Streak reversal & streak $\le-3$ & 1149 & $+29.69$ & $+17.42$ & 12.28 \\
I8 Streak continuation & streak $\ge3$ & 1748 & $-8.72$ & $-0.57$ & $-8.15$ \\
\bottomrule
\end{tabular}
\caption{Indicator claims, discovery split only (2019-04-01 to 2023-08-31),
net bps after 5\bps\ per trade. Baseline, long every name on every session:
$+0.69$\bps. All eight fail the both-halves gate; none cleared discovery.}
\label{tab:indicators}
\end{table}

\paragraph{The number retail reports is not the number a book earns.} The
per-trade mean flatters the portfolio mean in seven of eight claims. On I3 the
gap is 44.68\bps: a headline $+37.77$ per trade becomes $-6.91$ per session.
RSI-14 oversold fired on only 136 sessions at 1.90 trades apiece, and the
sessions carrying many simultaneous trades produced the return.

\paragraph{Thresholds are decoration; gradients are real.}
Table~\ref{tab:deciles} gives the decile profiles. The oversold end declines
smoothly from the first decile through the middle rather than stepping at any
value. Condition four of the decision rule is met mechanically (the first
decile beats the second for I1, I3 and I6), but the profile is a gradient, not
a level, which the pre-registration records as ``the threshold is not
special''. The MACD histogram runs the other way, rising to $+16.0$\bps\ in
the top decile, so the conventional ``$>0$'' rule dilutes a gradient across the
whole upper half and lands at $+1.25$\bps\ per trade, essentially the baseline.

\paragraph{Overbought does not mirror oversold.} Shorting RSI-14 above 70 loses
16.41\bps\ per session: after a conventional overbought reading the tape
continued upward. Fading a down-run (I7) reads $+17.42$; riding an up-run (I8)
reads $-0.57$. Whatever reversion exists on this universe sits on the downside.

\paragraph{The squeeze is refuted, and backwards.} In the lowest
Bollinger-bandwidth decile ($n=1{,}225$) the mean absolute next-session move is
67.15\bps, against 138.20\bps\ on all other sessions. A squeeze precedes moves
half the size of an ordinary session: ordinary volatility clustering, and the
opposite of the premise, with no cost assumption or gate needed to read it.

\begin{table}[t]
\centering
\small
\setlength{\tabcolsep}{4.2pt}
\begin{tabular}{@{}lrrrrrrrrrr@{}}
\toprule
Feature & D1 & D2 & D3 & D4 & D5 & D6 & D7 & D8 & D9 & D10 \\
\midrule
RSI-2 & 32.8 & 17.2 & 9.7 & 8.4 & $-0.2$ & $-3.6$ & $-13.2$ & 3.1 & 15.6 & $-12.9$ \\
RSI-14 & 18.0 & 7.8 & 6.3 & $-5.1$ & 0.1 & 6.9 & 7.3 & 10.6 & 1.9 & 3.0 \\
Bollinger \%B & 16.5 & 2.6 & 2.5 & 0.6 & 8.2 & 2.1 & 10.2 & 3.9 & 6.0 & 4.5 \\
MACD histogram & 0.7 & 5.2 & 3.5 & 6.5 & 8.7 & 5.2 & 1.6 & 7.7 & 1.7 & 16.0 \\
\midrule
Channel band position & 30.6 & 9.6 & $-0.1$ & 8.9 & 5.2 & $-8.3$ & 5.0 & 3.2 & 4.0 & 0.2 \\
Channel fit $r$ (signed) & 22.8 & 6.6 & $-0.7$ & 4.3 & $-1.6$ & $-0.4$ & 5.8 & 3.6 & 5.7 & 12.2 \\
ADX(14) & 4.8 & 3.1 & 1.6 & $-0.2$ & 2.8 & 7.8 & $-1.5$ & 10.6 & 15.3 & 14.1 \\
\bottomrule
\end{tabular}
\caption{Mean next-session gross return (bps) by decile of each feature,
discovery split, lowest decile first. Upper block: indicator campaign. Lower
block: channel campaign.}
\label{tab:deciles}
\end{table}

\subsection{Pivot-anchored channel breakouts}

Nothing cleared discovery, and the rejection is not a matter of sample
(Table~\ref{tab:channels}): every claim had 144 to 206 trades across 11 names and 113 to 141 sessions, against an 80-trade floor. All
five fail the net-mean, both-halves, doubled-cost and without-best-day gates,
and S1--S4 also fail the symbol-fraction gate.

\begin{table}[t]
\centering
\small
\begin{tabular}{@{}lrrrrr@{}}
\toprule
Claim & $n$ & Per-trade & Portfolio & vs.\ baseline & Sharpe \\
\midrule
S1 Upside breakout, long & 187 & $-20.99$ & $-12.59$ & $-13.41$ & $-0.90$ \\
S2 Downside breakout, short & 206 & $-49.46$ & $-42.49$ & $-41.67$ & $-2.71$ \\
S3 Upside breakout + ADX, long & 144 & $-16.70$ & $-13.59$ & $-14.41$ & $-0.90$ \\
S4 Downside breakout + ADX, short & 160 & $-59.28$ & $-52.34$ & $-51.51$ & $-3.05$ \\
S5 Band reversion (P2 control), long & 177 & $+2.22$ & $-7.36$ & $-8.18$ & $-0.63$ \\
\bottomrule
\end{tabular}
\caption{Pivot-anchored channel claims at the script's published defaults,
discovery split only (2019-04-01 to 2023-08-30), net bps after 5\bps\ per
trade. Baseline, long every name on every session: $+0.82$\bps.}
\label{tab:channels}
\end{table}

\paragraph{The signal is inverted on both sides at once.} S1 is long after an
upside breakout and loses; S2 is short after a downside breakout and loses
more. Read together, after price leaves the upper band the next session tends
to fall, and after it leaves the lower band it tends to rise: daily channel
breakouts revert. A drift artifact cannot make a long rule and its short
mirror lose simultaneously. S5, the only rule that trades reversion, is the only one with a positive
per-trade number, and it still fails because its 9.6\bps\ per-trade/portfolio
gap flips the sign.

\paragraph{The gradients run the wrong way for the script.} Channel band
position (Table~\ref{tab:deciles}) declines smoothly from $+30.6$\bps\ at the
bottom of the channel to roughly zero at the top, with no step at 1.96. Fit
quality is U-shaped: the most negative correlations are the best decile and
the most positive the second best, so strongly fitted channels of either sign
precede larger up-moves, and the sign does not work as the bias gauge the
script colours it as. ADX carries the cleanest gradient, up to $+15.3$\bps\ in
the ninth decile, which begins around 32; the default of 20 sits at the
boundary of the fourth decile, in the flat middle.

\paragraph{The ADX filter is directional.} Splitting each unfiltered breakout
claim's own sessions at ADX 20 asks the script's question properly. On the long
side the filter drops the worse trades ($-35.38$\bps\ per trade, $n=43$,
against $-16.70$ kept, $n=144$), as advertised; on the short side it drops the
better ones ($-15.32$, $n=46$) and keeps the half that loses nearly four times
as much ($-59.28$, $n=160$). On the long side it also improved the
trade mean ($-20.99\to-16.70$) while worsening the session mean
($-12.59\to-13.59$).

\subsection{The 232-cell single-rule grid}

The first campaign produced four discovery gate-passers out of 232 cells and no
promotions. The pre-registered top-three shortlist went to validation, and all
three failed every performance gate: net mean, both halves, without the best
day and doubled cost (Table~\ref{tab:grid}). The remaining 228 cells failed
discovery outright, and short cells were uniformly worse than their long
counterparts. Section~\ref{sec:artifact} explains why.

\begin{table}[t]
\centering
\small
\begin{tabular}{@{}lrrrr@{}}
\toprule
Cell (all long) & Disc.\ score & Val.\ bps/trade & Val.\ bps/session & Val.\ Sharpe \\
\midrule
20-day return $<-5\%$, close$\to$close & 0.889 & $+18.87$ & $-12.22$ & $-0.86$ \\
20-day return $>+5\%$, close$\to$close & 0.854 & $-4.04$ & $-11.17$ & $-1.41$ \\
20-day return $>+5\%$, open$\to$close & 0.824 & $-11.53$ & $-14.51$ & $-2.60$ \\
\bottomrule
\end{tabular}
\caption{The grid's pre-registered shortlist in validation (2024-08-16 to
2025-08-13), raw payoffs, 5\bps\ per trade. The holdout was never opened.}
\label{tab:grid}
\end{table}

The two follow-up campaigns, each a new frozen contract, are summarised in
Table~\ref{tab:grid2}. With a benchmark-relative payoff, all four first-campaign
passers disappeared and the two survivors were both short. One, short after a
five-day relative decline of more than 5\%, improved out of sample on every
performance measure and failed only the symbol-fraction gate, by one symbol
(0.375 against 0.40). The gate was not moved. The cell was named before the
third campaign ran; on 30 funds the gate passed comfortably and the effect
vanished. In the eight-fund universe SMH alone had carried about a third of
its trades. The only shape the 30-fund grid found, fading a one-day
relative advance, was positive out of sample at roughly $+3$ to $+4$\bps\ per
session and died at doubled cost. Across three campaigns and 696
pre-registered cells, nothing was promoted.

\begin{table}[t]
\centering
\small
\begin{tabular}{@{}lrr@{}}
\toprule
Short after 5-day relative return $<-5\%$, close$\to$close & 8 ETFs & 30 funds \\
\midrule
Discovery Sharpe & $+1.116$ & $-0.095$ \\
Discovery status & passed & rejected (5 gates) \\
Validation Sharpe & 2.064 & 0.344 \\
Validation bps/session & $+15.73$ & $+2.73$ \\
Validation symbol fraction (gate 0.40) & 0.375 (fail) & 0.567 (pass) \\
Validation concentration & 0.337 & 0.094 \\
\bottomrule
\end{tabular}
\caption{The benchmark-relative near-miss and its pre-named replication on a
wider universe. Concentration limits were 0.35 and 0.20 respectively.}
\label{tab:grid2}
\end{table}

\subsection{The HMM regime system}

The system was rejected on both assets by its own gates (Table~\ref{tab:hmm}).
No arm clears the Sharpe, hit-rate, $t$-statistic and both-baseline gates
together.

\begin{table}[t]
\centering
\small
\setlength{\tabcolsep}{4pt}
\begin{tabular}{@{}lrrrrrrrr@{}}
\toprule
 & \multicolumn{4}{c}{SPY daily, 3\bps/side} & \multicolumn{4}{c}{BTC/USD hourly, 15\bps/side} \\
\cmidrule(lr){2-5}\cmidrule(lr){6-9}
Arm & Total & Sharpe & Max DD & Hit & Total & Sharpe & Max DD & Hit \\
\midrule
System (regime $\times$ Kelly) & 0.0\% & 0.00 & 0.0\% & --- & $-1.2\%$ & $-1.92$ & 1.3\% & 29\% \\
Regime, fixed cap & $+24.3\%$ & 1.01 & 5.6\% & 44\% & $-7.7\%$ & $-0.67$ & 10.6\% & 27\% \\
Static trend rule & $+19.8\%$ & 0.68 & 7.9\% & 38\% & $-10.0\%$ & $-0.88$ & 10.0\% & 20\% \\
Buy and hold & $+100.6\%$ & 1.34 & 19.0\% & --- & $+33.4\%$ & 0.52 & 53.9\% & --- \\
Classifier only & $+1.2\%$ & 0.11 & 4.5\% & 54\% & $-10.2\%$ & $-1.34$ & 10.2\% & 11\% \\
Regime + classifier & $-0.2\%$ & $-0.02$ & 2.4\% & 59\% & $-10.0\%$ & $-1.40$ & 10.1\% & 11\% \\
\quad + confidence gate & $+6.7\%$ & 1.07 & 1.8\% & 62\% & $-10.1\%$ & $-2.07$ & 10.1\% & 11\% \\
\bottomrule
\end{tabular}
\caption{HMM regime system, walk-forward out of sample: SPY 2023-01-03 to
2026-10-01 (940 sessions), BTC/USD 2024-07-01 to 2026-10-03 (19{,}729
candles). Gates: Sharpe $>1.5$, max drawdown $<15\%$, hit rate $>55\%$,
$t>2$, beat buy-and-hold and the best static rule after costs.}
\label{tab:hmm}
\end{table}

On SPY the full system never traded. The base trend rule's Kelly inputs
measured on the fit window were a win probability of 0.31 and a payoff ratio
of 2.01, giving a negative Kelly fraction ($-0.036$) that the recipe sizes to
zero, as designed. The fixed-cap arm shows the regime layer underneath: it
beats the static rule on every risk number by sitting out CHOP and STRESS, and
cannot beat holding SPY through a rising market. The confidence-gated arm had
the best trade quality ($t=2.07$, 1.8\% drawdown) at 4\% time in market:
calibrated abstention helped, at the price of almost never trading.

On hourly bitcoin every rule-based arm lost money. The states carry no
direction: raw next-candle returns by state ranged from $-1.33$ to $+0.56$\bps,
against 30\bps\ per round trip. The frozen stop at twice hourly realised
volatility was hit within hours of most entries and the no-re-entry rule then
kept the arms out of the market; calibration ended at an expected calibration
error of 0.059, above the 0.05 gate, so sizing stayed at its floor. The HMM
behaves as a volatility-and-trend classifier with no directional edge per
state: useless as a trader, plausibly useful as a daily size regulator.

\subsection{Summary}

\begin{table}[t]
\centering
\small
\begin{tabularx}{\textwidth}{@{}lXl@{}}
\toprule
Family & What was tested & Outcome \\
\midrule
Drawn constructs & Fibonacci, regression channel, MA ribbon, recency support & 0 of 4; all fail validation \\
 & & and trail being long \\
Fibonacci level & 0.618 decile vs.\ its neighbours & loses to both, both splits \\
Indicator claims & RSI-2, RSI-14, MACD, \%B, streaks (8 rules) & 0 of 8 cleared discovery \\
Squeeze & low bandwidth precedes larger moves & refuted: 67.15 vs.\ 138.20\bps \\
Channel breakouts & 4 breakout rules and a reversion control & 0 of 5; breakouts revert \\
Single-rule grid & 232 cells, then 2 frozen follow-ups & 4, 2, 2 discovery passers; \\
 & (696 cells in all) & 0 promotions \\
HMM regime system & 7 arms, SPY daily and BTC hourly & rejected on both assets \\
\bottomrule
\end{tabularx}
\caption{Every pre-registered test reported in this paper.}
\label{tab:summary}
\end{table}

Table~\ref{tab:summary} collects the outcomes. Across 18 claims on the shared
discovery window, 696 grid cells and seven HMM arms on two assets, no rule
satisfied its pre-registered decision rule.

\section{The both-directions artifact in the rule grid}\label{sec:artifact}

All four discovery passers in the first grid campaign used the same feature,
the 20-day return, and they used it in both directions: long after a 20-day
decline of more than 5\%, and long after a 20-day advance of more than 5\%. A
condition whose opposite passes equally well carries no information about the
condition; what passed was the long side. The discovery window, August 2021 to
August 2024, was one in which holding these eight ETFs paid regardless of the
entry rule. The gates caught sample-size and stability problems, but every one
of them is a statement about a candidate's P\&L within the window, and none
can see that the whole window points one way. Validation, which did not share
that direction, removed the drift, and the effect went with it.

The leader's validation numbers show a second artifact layered on the first.
Long after a 20-day decline posted $+18.87$\bps\ per trade while losing
$12.22$\bps\ per session. A 20-day drawdown is a market-wide event: the
condition fires on all eight symbols on the same day, so a handful of macro
bounce days are counted eight times in the trade mean, while sessions on which
only one or two symbols qualified lost money. The follow-up campaign reports
the trade-minus-session difference directly: $+31$\bps\ for this leader, and
negative for the later near-miss, whose sessions with fewer trades did better.

Two rules follow and were adopted. A condition is read together with its
opposite, and a passing pair is a long-side artifact, not a signal. And a
payoff measured relative to the benchmark over the same interval introduces no
look-ahead and stops paying for drift; under it, the four passers vanished.
The channel campaign shows the reverse case: a long rule and its short mirror
both lost, which drift cannot produce.

\section{Discussion}\label{sec:discussion}

\subsection{Indicators underperform simply being long}

The most uncomfortable comparison is not against zero but against holding. In
the premise campaign's validation window the market was mildly negative
($-3.11$\bps\ per session), and every premise lost between two and twelve
times as much. Every channel rule, long or short, trailed the always-long
baseline by 8 to 52\bps\ per session in discovery. The HMM regime layer
improved every risk statistic against a static trend rule and still finished
far behind buy-and-hold on SPY; on bitcoin it lost money while holding made a
third.

The mechanism is common. These rules spend much of their time out of the
market or short, and their entries concentrate in particular states of the
tape. Where those states carry no persistent directional information, as the
decile profiles suggest, the rule gives up the drift it would have earned by
holding and pays costs for the privilege. Retail evidence rarely draws the
always-long line on the same chart and rarely weights by session; the
per-trade gaps of 44.68\bps\ for RSI-14 oversold and 9.6\bps\ for the
channel reversion control show how much that alone can flatter a rule.

The decile profiles carry the positive content. For three unrelated constructs
(a Fibonacci level, an oscillator threshold and a channel band multiple) the
named level was a point on a smooth profile rather than a step. A rule that
takes one conventional cut of such a profile can make or lose money depending
on the window, and the cut itself is not what the market respects.

\subsection{A premise that passed every discovery gate and lost in validation}

The regression-channel premise, P2, is the instructive case. A rising 20-day
trend with $R^2$ above 0.5, bought when price is in the lower third of its
range, passed all nine discovery gates at $+14.72$\bps\ per session on adjusted
bars ($+16.26$ on the original bars, with a Sharpe ratio of 1.655), and then
returned $-22.64$\bps\ per session in validation ($-22.32$ originally, Sharpe
$-2.589$). Nothing was fitted: the rule and its parameters were frozen before
any data was staged, there was no grid, and the premise is stated exactly as
popular scripts state it.

This is not overfitting in the usual sense, because there was nothing to
overfit. It is the more general phenomenon of which overfitting is a special
case: one window is one draw, and a plausible premise can look excellent in one
draw and invert in the next without anyone tuning anything. A process that
accepted on discovery evidence, even with nine conjunctive gates, would have
promoted this rule. The channel campaign then asked whether P2 failed because
of its premise or its fixed window, by re-expressing band reversion on a
pivot-anchored channel (S5). S5 failed in discovery, so the variable window did
not rescue the premise.

\section{Limitations}

Each test uses one parameterisation per premise, daily bars (hourly for one
HMM run) and one decision per session at the close. These are the premises as
conventionally stated, not every variant an author might choose, and nothing
here speaks to discretionary chart reading, intraday use, or the scripts'
drawn output; only signals were tested, and the channel script only at its
shipped defaults. Three of the
eleven listed scripts (order flow, head-and-shoulders detection and an
intraday RSI scalper) were out of scope from the start.

Costs are assumed at 5\bps\ per trade, not measured fills, and two grid
follow-ups died at doubled cost against a number nobody measured. The
twelve-name universe is concentrated in large technology names and holds only
eleven names in discovery. The shared discovery window (April 2019 to August
2023) contains the COVID drawdown and rebound, the most likely home of the
episodic behaviour the both-halves gate rejected; this was not verified by
sub-period attribution, which would read discovery a second time to explain
away a rejection. The grid's validation is a single twelve-month window. The HMM verdicts are
specific to the recipe's frozen base rule, whose volatility-scaled stop is the
main reason the hourly arms barely traded. Finally, the author designed the
engine and wrote this paper; the full campaign records behind each number are
available from the author on request.

\section{Conclusion}

Tested one rule each at conventional settings, under pre-registration, with
being long as the baseline and the session as the unit, the premises behind
popular technical-analysis scripts do not survive. The Fibonacci level
is the worst place in its own range; oscillator thresholds and channel band
multiples are points on gradients; breakouts revert; the squeeze precedes
quieter sessions, not louder ones; a regime model sizes risk but does not
predict direction. The most useful findings are about method. A rule that
passes in both directions has found drift; a per-trade mean on a correlated
universe overstates what a portfolio earns; a premise can pass every gate in
one window and invert in the next with nothing fitted; and a holdout that
cannot change any verdict is better left unread.

\paragraph{Reproducibility.} The evaluation engine is open
source~\cite{zhang2026engine} at\\
\repo.\\
Market data are not redistributed; campaign records are available from the
author on request.

\aboutauthor

\paragraph{Disclaimer.} Research only. All backtests are hypothetical and
not investment advice.

\end{document}

%% file: author-note.tex
\newcommand{\paperauthor}{Henry Zhang\\\paperaffiliation\\\texttt{github.com/henryzhangpku}}
\newcommand{\aboutauthor}{%
\paragraph{About the author.} Henry Zhang is a quantitative engineer with
fifteen years building research platforms and production trading systems,
including eight years at BlackRock and two at PIMCO. The research engine used here
is open source at
\url{https://github.com/henryzhangpku/autonomous-quant-researcher}; more
research and notes at \url{https://henryzhang.substack.com} and
\url{https://www.officialhenryzhang.com}.}